\documentclass[esd, manuscript]{copernicus}

\DeclareUnicodeCharacter{00B0}{\ensuremath{^\circ}}
\DeclareUnicodeCharacter{03B1}{\ensuremath{\alpha}}
\graphicspath{{figures/}}
\usepackage{xcolor}
\usepackage{booktabs}
\usepackage{cleveref}
\usepackage{placeins}

\newcommand{\Sv}{\,\text{Sv}}    % 1 Sv = 10^6 m^3/s
\newcommand{\gkg}{\,\text{g/kg}}
\newcommand{\CO}{CO\ensuremath{_2}}

\newlength{\ovboxw}     % 3-Box model column
\newlength{\ovmidw}     % Boussinesq and CLIMBER-X columns
\newlength{\ovplasimw}  % PlaSim-LSG column (fills the remaining width)
\newcommand{\ovsharedthree}[1]{\multicolumn{3}{>{\raggedright\arraybackslash}p{\dimexpr\ovboxw+2\ovmidw+4\tabcolsep\relax}}{#1}}
\newcommand{\ovsharedtwo}[1]{\multicolumn{2}{>{\raggedright\arraybackslash}p{\dimexpr2\ovmidw+2\tabcolsep\relax}}{#1}}

\begin{document}
\nolinenumbers

\title{Coherence of AMOC resilience across a model hierarchy}

\Author[1,2]{Andreas}{Morr}
\Author[3,4]{Reyk}{Börner}
\Author[3,4]{Sjoerd}{Terpstra}
\Author[1]{Christian}{Kuehn}

\affil[1]{Technical University of Munich, Munich, Germany}
\affil[2]{Potsdam Institute for Climate Impact Research (PIK), Member of the Leibniz Association, Potsdam, Germany}
\affil[3]{Institute for Marine and Atmospheric research Utrecht, Department of Physics, Utrecht University, Utrecht, the Netherlands}
\affil[4]{Centre for Complex Systems Studies, Department of Physics, Utrecht University, Utrecht, The Netherlands}

\correspondence{Andreas Morr (andreas.morr@tum.de)}

\runningtitle{Coherence of AMOC resilience across a model hierarchy}
\runningauthor{A. Morr et al.}

%% Inserted by Copernicus during typesetting.
\received{}
\pubdiscuss{}
\revised{}
\accepted{}
\published{}


\firstpage{1}

\maketitle

\begin{abstract}
The Atlantic Meridional Overturning Circulation (AMOC) is a critical component of the global climate system, and its potential collapse one of the most consequential climate tipping events. Quantifying AMOC resilience, that is, its capacity to maintain the active circulation state under external perturbations, is therefore of high scientific and societal importance. Resilience is a multifaceted concept, encompassing many notions of system response. Whether these distinct notions yield consistent signals across models of different complexity has not been systematically examined. Here, we address this question by analysing four models representing the AMOC that span a hierarchy in physical complexity: (i) a 3-box salinity model, (ii) a two-dimensional latitude-depth Boussinesq model, and the Earth system models of intermediate complexity (iii) CLIMBER-X and (iv) PlaSim-LSG. Across the hierarchy, we compute model-specific implementations of four complementary resilience concepts: local resilience, convergence time, basin volume, and minimal critical shock. Under forcing changes that mimic a \CO{} increase, no resilience measure changes in the same direction across all four models, and different measures often disagree within the same model. Local resilience declines, consistent with critical slowing down, only in two of the four models. These observations point to potential deficiencies in model compatibility and challenges in applying resilience concepts in real-world systems. Our findings have direct implications for the detectability and anticipation of a possible AMOC collapse from observational or model-based early-warning signals.

\end{abstract}

\section{Introduction}
\label{sec:intro}

The Atlantic Meridional Overturning Circulation is one of the dominant features of the Earth's ocean, transporting large amounts of warm, saline surface waters northward across the Atlantic and returning cold, deep North Atlantic water southward at depth \citep{Talley2003DataBasedMeridionalOverturning, Johns2023AMOCHeatTransport}. This large-scale transport pattern facilitates the relatively mild climate of Western Europe and plays a central role in the global carbon and heat cycles \citep{Ganachaud2000ImprovedEstimatesGlobal, Jackson2015AMOCImpact, Schaumann2025AMOCCarbonCosts}. Palaeoclimate records document repeated rapid transitions during the Pleistocene, so-called Dansgaard–Oeschger events, that are believed to have been accompanied by transitions between an active (AMOC-on) and a weakened or collapsed (AMOC-off) state \citep{Dansgaard1984DO, Clark2002AMOCAbruptClimate, Menviel2020DOIceOscillation}. Under continued anthropogenic forcing, rising sea surface temperatures, freshening of the North Atlantic from increased precipitation, and Greenland ice-sheet melt may push the AMOC towards a similar transition \citep{Yang2016AMOCFreshwater, Lohmann2021RiskTippingOverturning, ArmstrongMcKay2022TippingPoints, VanWesten2024PhysicsBasedEWS}.

More concretely, in background climate configurations where at least two stable AMOC equilibria coexist (the on and off states), the system can be permanently tipped from one to the other by crossing a critical forcing threshold leading to the annihilation of one of the formerly stable states (bifurcation-induced tipping) or by a sufficiently large state perturbation (shock-induced tipping) \citep{Ashwin2012tipTypes, Alkhayuon2019AMOCRateTipping}. Rate-induced tipping is another pathway, though it is not relevant to this work \citep{Ritchie2023RateInducedTipping, VanWesten2026FailureTrackStable}. In the bifurcation-theory framework for AMOC tipping, the transition to the off state is often conceptualised as a saddle-node bifurcation of the on-state and a subsequent self-sustaining convergence to the only remaining stable state \citep{Stommel1961CircModel, VanWesten2025SaddleNodeAMOC}. A shock-induced transition, on the other hand, can be understood as an exit of the system state from the basin of attraction associated with the AMOC on state. In both frameworks, the AMOC is investigated as an autonomous dynamical system that may be influenced by slow parameter changes or external perturbations, such as noise. This allows for the characterisation of the system in terms of several quantities, collectively termed resilience \citep{Krakovska2024ResilienceDynamicalSystems}.

One important notion of resilience has been applied to the AMOC in the context of a bifurcation-induced transition. As the system approaches such a transition through a gradual change in the background climate, the stable on-state's attractive forces weaken, a phenomenon known as critical slowing down (CSD) \citep{Jeffries1985Observation, Scheffer2009EWSNature, Kuehn2013CSDVar}. CSD manifests in observable statistics: near the bifurcation, the dominant eigenvalue of the linearised system approaches zero, leading to increases in variance and autocorrelation of system fluctuations \citep{Held2004CSDDetection, Dakos2008CSDClimate}. These generic signatures have motivated a large body of research on early-warning indicators of tipping in climate systems \citep{Lenton2011EarlyWarningClimate, Boers2021AMOCEWS, Ditlevsen2023AMOCPrediction}.

Yet CSD-based indicators capture only the system's reaction to small perturbations around the equilibrium, known as local resilience, quantifying how the on-state changes locally as the bifurcation is approached. A complementary perspective is provided by non-local resilience concepts, which characterise the size and geometry of the basin of attraction of the on-state and therefore also capture the system's capacity to recover from larger perturbations \citep{Holling1973ResilienceStabilityEcological, Gunderson2000EcologicalResilienceTheory, Menck2013BasinStability}. A comprehensive assessment of the resilience of the AMOC on state should encompass many different notions. In this work, we consider four resilience measures with the following heuristic definitions and interpretations. The concrete implementation and calculations for each model will vary and are explained in Section \ref{sec:methods}.

\begin{enumerate}
  \item \textbf{Local resilience}: capacity of a system to continuously absorb small perturbations to its equilibrium on-state, such as environmental noise and internal variability \citep{Pimm1984Resilience}.
  \item \textbf{Convergence time}: duration trajectories take to return to the on-state equilibrium after a large perturbation \citep{Neubert1997AlternativeResilience}.
  \item \textbf{Basin volume}: the volume fraction of a reference region of initial conditions that converges to the on-state \citep{Menck2013BasinStability}.
  \item \textbf{Minimal critical shock}: the smallest instantaneous perturbation that moves the system out of the basin of attraction of the on-state \citep{Klinshov2015DistanceThresholdNumerical, Halekotte2020MinimalFatalShocks}.
\end{enumerate}

In natural systems, controlled perturbation experiments are rarely feasible, making direct estimation of non-local resilience quantities from observations difficult. This is especially true for the AMOC, and numerical models, therefore, play an essential role. Climate models span an enormous range of complexity, from specialised conceptual models to full Earth system models (ESMs) with millions of degrees of freedom. The first challenge is to consistently define resilience measures for both simple models and more complex counterparts that include additional processes and spatial heterogeneity \citep{Stouffer2006InvestigatingCausesAMOC, Schneider2017EarthSystemModeling}. We do this by projecting the dynamics onto the two-dimensional space spanned by average North Atlantic and Tropical Atlantic salinity. Using this projection, we compute comparable resilience measures across the hierarchy with the expectation that they represent the same underlying system qualities. If measures disagree across the hierarchy, it could mean that the state-space reduction did not preserve the essential dynamics or that different physical processes enter the resilience computation in an incompatible way. The extrapolation of findings from simple models to more complex ones, or to the real-world system, is then harder to justify. Several studies have examined individual resilience concepts in the context of the AMOC at specific levels of model complexity \citep{Rahmstorf2005AMOCHystersis, Cimatoribus2014AMOCBoxModel, Boers2021AMOCEWS, Ditlevsen2023AMOCPrediction, Jacques-Dumas2024RareEventResilience}, but a systematic, multi-measure comparison across a model hierarchy is lacking.

Our analysis combines four modelling studies that span many orders of magnitude of spatial resolution and number of resolved processes: (i) a conceptual 3-box salinity model \citep{Wood20195BoxModel, Alkhayuon2019AMOCRateTipping}, (ii) a latitude-depth Boussinesq partial differential equation model \citep{Dijkstra1997AMOCPDE, Soons2025MostLikelyNoiseinduced, Esclapez2026ConstructingEfficientScore}, and the Earth system models of intermediate complexity (iii) CLIMBER-X \citep{Willeit2022EarthSystemModel} and (iv) PlaSim-LSG \citep{Maier-Reimer1993MeanCirculationHamburg, Fraedrich2005PlanetSimulatorUser, Angeloni2020EvaluationClimateSensitivity}. Section~\ref{sec:methods} describes each model and the concrete resilience measures computed for it. Section~\ref{sec:results} compares the resulting trends across the hierarchy, measure by measure. In Section~\ref{sec:discussion}, we place the agreement and disagreement between measures and models in the context of the investigated hierarchy and discuss implications for research on the AMOC and early-warning detection of potential tipping.

\section{Methods}
\label{sec:methods}

\begin{figure}[tp]
  \centering
  \includegraphics[width=\textwidth]{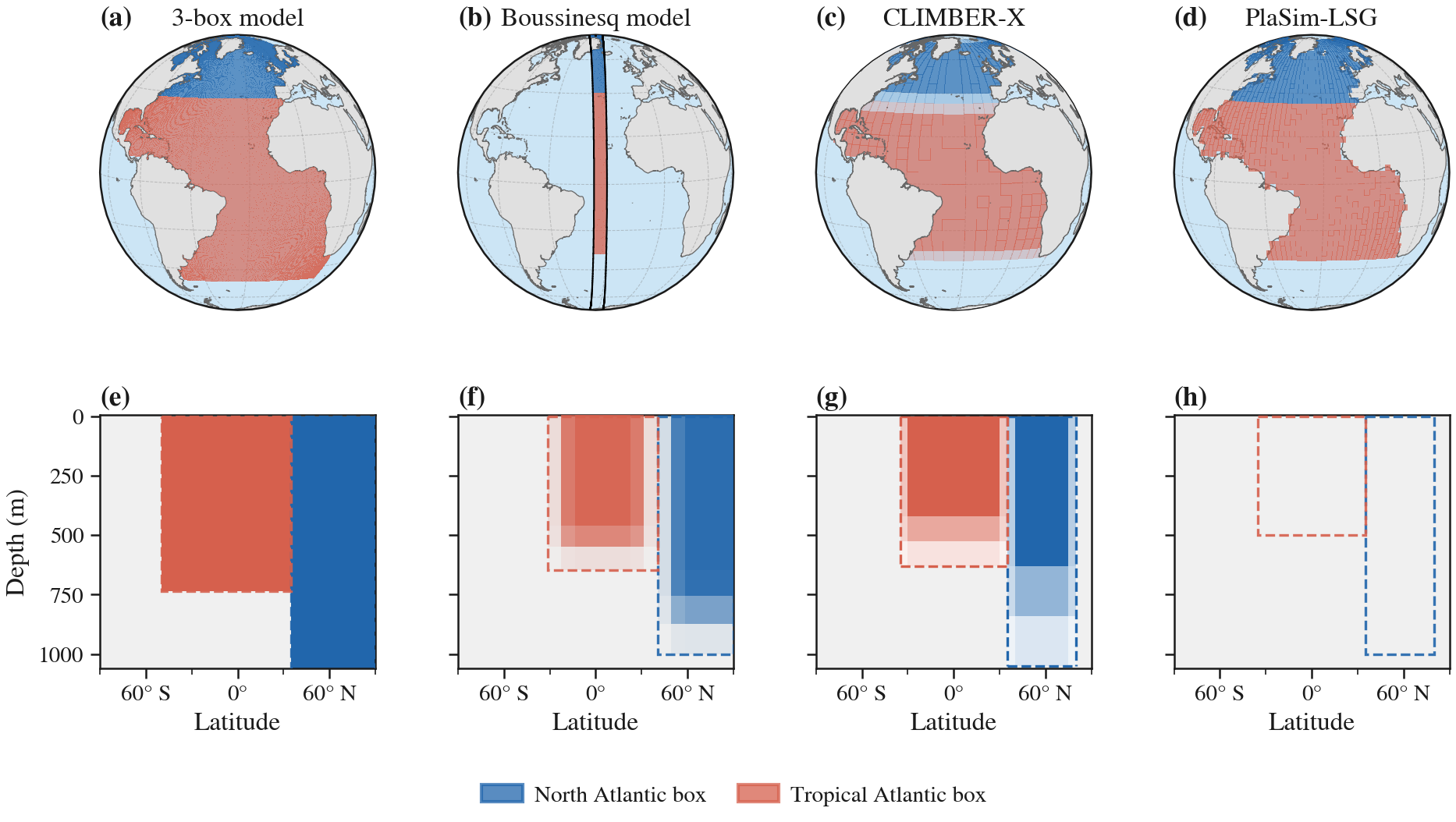}
  \caption{\textbf{Perturbation and read-out geometry across the model hierarchy.}
  Geographic salinity regions used for the perturbations (shaded regions) and readouts (dashed boxes). Perturbations are tapered to ensure smoother, numerically stable integration of each initial condition. Each prescribed perturbation size is enforced as the average over the entire tapered region (equal to the read-out region). The box geometry associated with the 3-box model is approximately reproduced from the model conception in \cite{Wood20195BoxModel}.}
  \label{fig:perturbations-overview}
\end{figure}

We compute a common set of resilience measures for each model while respecting the experimental possibilities at different levels of the hierarchy. More concretely, we analyse trajectories from perturbed initial condition ensembles of different sizes. We investigate perturbations and convergence in the reduced space defined by North Atlantic and Tropical Atlantic average salinity. Overall salinity is conserved by applying a compensating perturbation in the remaining parts of the world ocean. Figure \ref{fig:perturbations-overview} illustrates the model-specific perturbation and diagnostic regions, and their implementation is explained in the respective subsections below. Table \ref{tab:overview} gives an overview of the concrete meaning and estimation routine for each resilience measure across the models. Initial conditions in the 3-box, Boussinesq, and CLIMBER-X experiments are probed within rectangles bounded by $\pm2\gkg{}$ relative to the salinities of the respective equilibrium AMOC-on state. This is done by evenly sampling a grid of initial conditions spanning the rectangle. PlaSim-LSG is an exception, since we analyse existing edge-track and equilibrium runs from \cite{Borner2026GlobalStabilityAtlantic} using two salinity readouts in the North and Tropical Atlantic. These trajectories constitute a specific kind of perturbed initial-condition experiment, as they record the evolution towards the on state from near the basin boundary separating the on- and off-states.

We repeat the resilience analysis across a global-warming forcing coordinate mimicking atmospheric \CO{} concentration, as specified for each model below. This allows us to compare directional trends of resilience, which are more meaningful across models than absolute values expressed in model-specific units. All perturbed initial conditions are applied to the model's equilibrium conditions at the respective global-warming forcing. Convergence is always evaluated numerically as the entrance of a neighbourhood around the equilibrium salinities. We therefore probe the asymptotic dynamical properties of these models after equilibration, which may differ substantially from the model's transient properties under realistic anthropogenic forcing \citep{Bonan2022TransientEquilibriumResponses, VanWesten2026FailureTrackStable}. The resilience of the AMOC on-state is the primary focus throughout, though all analyses could also be carried out for other stable equilibria when present.

\begin{table}[p]
  \centering
  \small
  \setlength{\tabcolsep}{4pt}
  \setlength{\ovboxw}{3.7cm}%
  \setlength{\ovmidw}{3.2cm}%
  \setlength{\ovplasimw}{\dimexpr\textwidth-1.9cm-\ovboxw-2\ovmidw-8\tabcolsep\relax}%
  \caption{\textbf{Overview of resilience-measure implementations across the model hierarchy.} Entries spanning several columns apply to each of the spanned models.}
  \label{tab:overview}
  \begin{tabular}{@{}>{\raggedright\arraybackslash}p{1.9cm}>{\raggedright\arraybackslash}p{\ovboxw}*{2}{>{\raggedright\arraybackslash}p{\ovmidw}}>{\raggedright\arraybackslash}p{\ovplasimw}@{}}
    \toprule
    & \textbf{3-Box model} & \textbf{Boussinesq} & \textbf{CLIMBER-X} & \textbf{PlaSim-LSG} \\
    \midrule
    Equilibrium AMOC strength
      & Overturning flux $q$ at the on-state fixed point (see SI).
      & Streamfunction extremum at $26°\text{N}$ of the on-state fixed point.
      & Maximum of the Atlantic overturning streamfunction at $26°\text{N}$; trailing 500-year mean of the equilibrium run.
      & Maximum of the Atlantic overturning streamfunction between $46°$ and $66°\text{N}$; mean over the on-state equilibrium run. \\
    \addlinespace[3pt]
    Initial conditions
      & $100\times100$ grid over $\pm2\gkg{}$.
      & $20\times20$ grid over $\pm2\gkg{}$.
      & $9\times9$ grid over $\pm2\gkg{}$.
      & Edge-track and equilibrium runs from \citet{Borner2026GlobalStabilityAtlantic}. \\
    \addlinespace[3pt]
    Time horizon
      & $100\,000$ years ($5000$ years for the comparison in Sect.~\ref{sec:results}).
      & $5000$ years.
      & $5000$ years.
      & -- \\
    \addlinespace[3pt]
    Convergence
      & \ovsharedthree{Final entry into a $0.05\gkg{}$ neighbourhood around the on state before the time horizon.}
      & First entry into the $4\sigma$ covariance ellipse of the equilibrium run. \\
    \midrule
    Local resilience
      & Negative real part $-\mathrm{Re}(\lambda_{\max})$ ($\mathrm{yr}^{-1}$) of the least stable Jacobian eigenvalue, evaluated via numerical differentiation.
      & \ovsharedtwo{Projected recovery rate ($\mathrm{yr}^{-1}$), obtained from the multipliers of a linear map fitted to annual salinity anomalies.}
      & Inverse long-axis length of the on-state $1\sigma$ covariance ellipse ($(10^{-3}\,\mathrm{g/kg})^{-1}$). \\
    \addlinespace[3pt]
    Convergence time
      & \ovsharedthree{Mean return time of the returning perturbed trajectories.}
      & Mean transit time from the last edge-state $4\sigma$ ellipse visit to the first on-state $4\sigma$ ellipse entry. \\
    \addlinespace[3pt]
    Basin volume
      & \ovsharedthree{Fraction of the perturbed initial conditions converging to the on state.}
      & Not estimated because the available edge tracks do not thoroughly sample a reference region of state space. \\
    \addlinespace[3pt]
    Minimal critical shock
      & \ovsharedthree{Minimum salinity-plane distance from the on state to a sampled initial condition not converging to the on state.}
      & Gap between the on-state and edge-state $4\sigma$ Gaussian ellipses along the line joining their centres in the deep-box salinity plane. \\
    \bottomrule
  \end{tabular}
\end{table}

\subsection{3-Box salinity model}
\label{sec:methods:boxmodel}

We adopt the 3-box salinity model introduced by \citet{Alkhayuon2019AMOCRateTipping} as a reduction of the original 5-box model introduced by \citet{Wood20195BoxModel}. The original model partitions the Atlantic--Indo-Pacific basin into five boxes: North Atlantic ($N$), Tropical Atlantic ($T$), Southern Ocean, Indo-Pacific, and a Deep box. In the 3-box reduction, the North and Tropical Atlantic salinity anomalies, $S_N$ and $S_T$, are the only two dynamical state variables. The slow variables of Southern Ocean and Deep-box salinities are prescribed as constants by the parameter vector, while Indo-Pacific salinity is derived at each time from overall salinity conservation. The exact model equations and parameters are given in the Supplementary Information (SI).\footnote{The SI will be made available with the journal version of this article. It can be obtained from the corresponding author on request.}

\citet{Wood20195BoxModel} calibrated two distinct parameter sets for the model: one for a pre-industrial climate ($p_{1\times}$) and one for a doubled-\CO{} climate ($p_{2\times}$) in the FAMOUS Earth System model. We construct a continuum of models through the full parameter vector as $p(r)=p_{1\times}+r(p_{2\times}-p_{1\times})$. Thus $r=0$ and $r=1$ correspond to 280 and 560 ppm, respectively, while $r>1$ denotes linear extrapolation beyond the doubled-\CO{} parameter vector. We investigate the system from 280 through $907\,\text{ppm}$ in steps of $14\,\text{ppm}$ and narrower steps towards the end of the range. When the linear parameter ramp is extrapolated further, the on-state loses stability in a Hopf bifurcation at about $908\,\text{ppm}$, beyond which only the reversed off-state is found.

All numerical experiments and resilience calculations are performed using the Julia package Attractors.jl \citep{Datseris2023FrameworkGlobalStability}. This computational framework enables efficient integration of large initial-condition ensembles and the simultaneous continuation of multiple resilience measures along a parameter change \citep{Morr2026ComputingResilienceMeasures}. At each \CO{} level, we probe the two-dimensional state space with a $100\times100$ grid of initial conditions in a $\pm 2\gkg{}$ rectangle centred on the on-state attractor. From these, we derive basin volume as the fraction of trajectories converging to the on state, the minimal critical shock as the minimum distance of the on state to an initial condition outside the basin, and convergence time as the mean time to reach a $0.05\gkg$ neighbourhood within $100\,000$ model years. The low computational cost of the 3-box model makes it feasible to investigate its full transients, even with its very slow convergence near the disappearance of the on-state. To assess how the horizon affects the resilience measures, we additionally evaluate model convergence with a $5000$-year horizon also used in the following two models. 

\begin{figure}[tp]
  \centering
  \includegraphics[width=\textwidth]{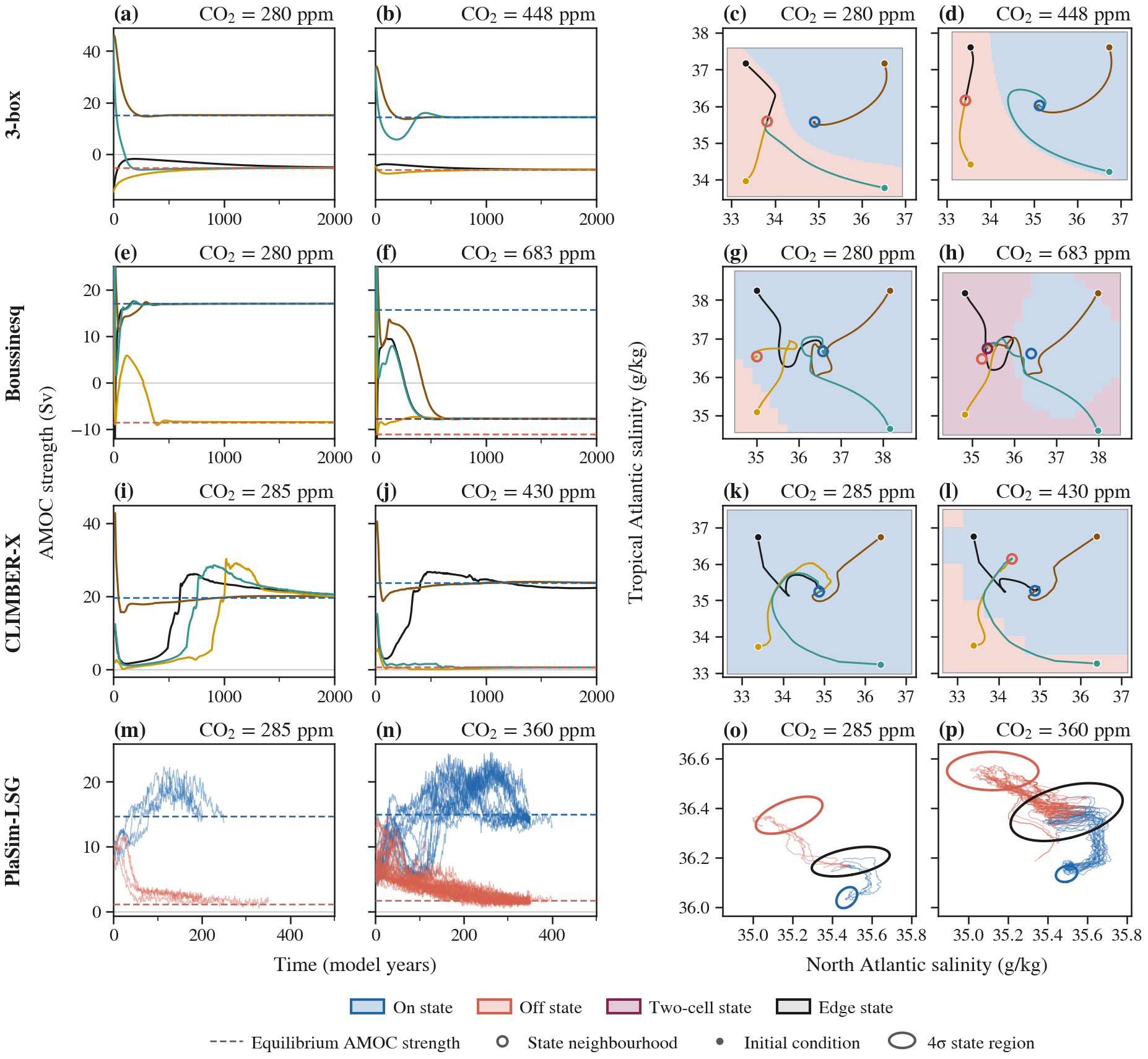}
  \caption{\textbf{Response of the four models to salinity perturbations.}
  Each row corresponds to one model at two \CO{} levels. The first two columns show the AMOC strength along example trajectories and the last two columns show the same trajectories in the plane of North and Tropical Atlantic box salinity (boxes illustrated in Fig.~\ref{fig:perturbations-overview}). For the 3-box model (a--d), the Boussinesq model (e--h), and the CLIMBER-X model (i--l), rings mark the $0.05\gkg{}$ state neighbourhoods, drawn enlarged. For the PlaSim-LSG model (m--p), ellipses show the $4\sigma$ regions of the on, off and edge states.}
  \label{fig:models}
\end{figure}

Local resilience is computed from the numerically derived Jacobian of the model's right-hand side at the on-state. The resilience is measured as $-\mathrm{Re}(\lambda_\mathrm{max})$, where $\lambda_\mathrm{max}$ is the eigenvalue with the largest real part. This is the central quantity in the critical slowing down framework, where $-\mathrm{Re}(\lambda_\mathrm{max})$ eventually vanishes as the system approaches a bifurcation tipping point. In Figure~\ref{fig:models}a--d, we map out the local basin geometry on a regular grid and show several example trajectories in terms of AMOC strength and state-space evolution.

\subsection{Boussinesq latitude-depth model}
\label{sec:methods:boussinesq}

The second model in our hierarchy is a latitude-depth Boussinesq model of the meridional overturning circulation. It represents a two-dimensional fluid as a longitudinal cross-section of a rectangular ocean basin (see Fig.~\ref{fig:perturbations-overview} for an illustration of the conceptual link to the Atlantic Ocean). The model evolves temperature, salinity and vorticity on a $21\times41$ grid of discretised latitude and depth points, with the streamfunction diagnosed from vorticity. The surface layer is subjected to a thermal forcing and a prescribed salinity flux, with cooling and salt removal at high latitudes and warming and salt addition in the tropics. This model is much less expensive than global circulation models but already contains spatially structured salinity fields and overturning, making it a useful intermediate step between the conceptual box model and the spatially three-dimensional climate models.

We introduce a forcing parameter $\gamma$ that reduces the equator-to-pole thermal contrast by a factor $1-\gamma$ and increases the equator-to-pole salinity-flux contrast by $1+\gamma$. We use $C=C_{\mathrm{pi}}\;2^{\gamma/0.07}$ as an illustrative \CO{} coordinate, with $C_{\mathrm{pi}}=280$ ppm. The temperature influence is motivated by the reduction in the tropical-to-polar atmospheric temperature contrast associated with polar amplification \citep{Hahn2021ContributionsPolarAmplification}; the derivation and its assumptions are given in the SI. The equal fractional change in freshwater forcing is motivated by a projected intensification of the hydrological cycle under global warming \citep{Held2006RobustResponsesHydrological, Durack2012OceanSalinitiesReveal}. We choose 20 forcing values between $\gamma=0$ and $0.11$, with finer spacing near the upper end. The on-state equilibrium is found up until $\gamma=0.1085$. Beyond this value, we find no on-state equilibrium, potentially due to a bifurcation in the high-dimensional dynamical system \citep{Dijkstra1997AMOCPDE}. We find two alternative equilibria over a large range of forcing values: a reversed-circulation equilibrium and a haline two-cell equilibrium with polar upwelling and equatorial sinking (see SI Fig.~S1). The governing equations, equilibrium descriptions, and the numerical implementation are given in the SI.

Initial-condition perturbations are applied to regions of the latitude-depth plane that respect the discretisation. We use a fixed affine conversion from non-dimensional model salinity to \gkg{} (we again refer to the SI for details). The North Atlantic box covers $40.5°$--$90°\text{N}$ and the Tropical Atlantic box $31.5°\text{S}$--$40.5°\text{N}$. For a nominal basin depth of $4000\,\text{m}$, the North Atlantic box extends to about $1000\,\text{m}$ and the Tropical Atlantic box to about $650\,\text{m}$ depth (cf.~Fig.~\ref{fig:perturbations-overview}). The applied salinity anomalies are tapered, meaning they decrease smoothly to zero over a few model grid cells near the box boundaries. This avoids introducing sharp salinity gradients at the box edges and makes the numerical integration more stable. The anomalies are scaled such that they change the box mean over each box by $(\Delta S_N,\Delta S_T)$ on a $20\times20$ grid spanning $\pm2\gkg{}$ in each coordinate. The salinity readouts are simple volume-weighted means over the same two boxes without tapering. A uniform compensating anomaly outside both boxes conserves the total salt content of the basin.

Each trajectory is integrated for 5000 model years and classified against the equilibrium positions in the salinity perturbation plane. That is, a trajectory is said to converge to the on-state if it ends inside a $0.05\gkg{}$ neighbourhood of the on-state. The convergence time is defined as the time until the final observed entry into that neighbourhood. For local resilience, we run eight additional salinity perturbations with a radius of $0.01\gkg{}$, evenly spaced on a circle around the on-state, together with an unperturbed control. Each of these runs lasts 150 model years. At each model year, we subtract the salinities of the unperturbed control from those of each perturbed trajectory, defining $x_t=S^{\rm pert}(t)-S^{\rm control}(t)$. We fit a $2\times2$ map $x_{t+1}=M x_t$ by least squares within years 10--150. Its multipliers $\mu_k$ define the eigenvalues $\lambda_k=\log(\mu_k)/(1\,\mathrm{yr})$ of a continuous-time transition matrix at a yearly time step, and the local resilience is $-\max_k\mathrm{Re}(\lambda_k)$. It is the slowest effective recovery rate in the two-dimensional salinity projection.

The AMOC strength is defined as the extremum of the model streamfunction over depth at $26°\text{N}$. We apply a fixed normalisation so that the unforced on-state strength is set to $17\Sv{}$. We also use a scale of 100 model years per non-dimensional time unit, chosen so that convergence times are of the same order of magnitude as in the other models.
Figure~\ref{fig:models}e--h shows four trajectories at $\gamma=0$ and $0.09$, or 280 and $683\,\text{ppm}$ in our stylised \CO{} conversion. Unlike the 3-box model, where the salinities $S_N$ and $S_T$ span the full state space, our projection of the Boussinesq model dynamics onto these variables results in a loss of information. One symptom of this is that the position of the reversed state equilibrium lies in the projected basin of attraction associated with the on-state (Fig.~\ref{fig:models}g). This indicates that the omitted variables are essential to understanding the model's transient behaviour. This inevitably leads to a loss of strict equivalence of the resilience measures built on this transient behaviour, though we maintain the premise that the applied perturbations probe conceptually similar system qualities across models.

\subsection{CLIMBER-X}
\label{sec:methods:climberx}

CLIMBER-X \citep{Willeit2022EarthSystemModel} is a fast Earth system model of intermediate complexity (EMIC) that couples a 3-D frictional-geostrophic ocean model, a 2.5-D statistical-dynamical atmosphere, a dynamic-thermodynamic sea-ice model, and land-surface components. The ocean component resolves the full three-dimensional salinity and temperature fields, including the main overturning circulation cells, at a resolution of approximately $5°\times 5°$ with 23 vertical levels. CLIMBER-X is computationally efficient enough to permit multi-millennial integrations, making it well-suited for exploring the state space through moderately sized perturbation ensembles. We equilibrate CLIMBER-X over $20\,000$ years at 15 prescribed atmospheric \CO{} concentrations between 285 and $600\,\text{ppm}$ and use the resulting states as the starting point for our experiments.

The North Atlantic salinity box comprises Atlantic-basin discretisation cells from $35°$--$80°\text{N}$ and the Tropical Atlantic box comprises Atlantic-basin cells from $35°\text{S}$--$35°\text{N}$ (Fig.~\ref{fig:perturbations-overview}). The former covers the top 13 ocean layers, down to about $1050\,\text{m}$, and the latter the top 11 layers, down to about $630\,\text{m}$. The North and Tropical box perturbations use a two-cell latitudinal taper and a two-layer vertical taper. As in the Boussinesq model, the tapered fields are normalised so that the volume-weighted mean anomaly over the hard readout box remains exactly equal to the prescribed salinity perturbation. The salt added to the two Atlantic boxes is uniformly compensated for in the remaining world ocean.

For our experiments, we apply instantaneous salinity perturbations directly to the model ocean's initial configuration, creating an ensemble of modified initial conditions. The North Atlantic and Tropical Atlantic perturbations each take the values $-2,-1.5,\ldots,2\gkg{}$, giving a $9\times9$ grid of 80 experiments per \CO{} level (not counting the zero-perturbation). This model is known to exhibit an AMOC off-state under high \CO{} concentrations when large constant freshwater forcing in the North Atlantic is applied \citep{Willeit2024GeneralizedStabilityLandscape}. In the present setup of pure initial salinity perturbations, we reach a collapsed AMOC state with near-zero overturning from strongly freshened initial conditions at $430\,\text{ppm}$ and above, which had not been previously observed for the CLIMBER-X model. As for the Boussinesq model, a run is assigned to the on-state if its salinities at the $5000$-year horizon lie within a $0.05\,\gkg{}$ neighbourhood of those of the unperturbed control run. We assign it to the off-state if salinities lie within $0.05\,\gkg{}$ of a derived mean off-state (see SI). By this metric, we implicitly treat the collapsed state as another equilibrium stable state of the model. The state indeed appears stable over a longer horizon, yet we also observe long transients that eventually converge back to the initial AMOC-on state (see SI Fig.~S2 for an exposition of the stable state salinity fields and long transients). The fundamental limitation of finite integration horizons for the analysis of resilience is discussed at the end of our work.

A further \CO{}-dependence concerns the long equilibration run itself. At higher \CO{} a new, qualitatively distinct stable state with a stronger AMOC replaces the previous steady state. This occurs when sea ice in the Northern Hemisphere retreats and the deep convection driving the AMOC expands into areas farther north \citep{Willeit2024GeneralizedStabilityLandscape}. The state which serves as the new unperturbed reference changes, as the equilibration spins the model into this strong AMOC state. Up to $330\,\text{ppm}$ the reference is the ``modern'' state, whereas from $345\,\text{ppm}$ onward it is the ``strong'' state. The resilience measures obtained from the perturbation experiments are therefore associated with the modern state at $285$--$330\,\text{ppm}$ and with the strong state at $345$--$600\,\text{ppm}$. The basin volume reported for CLIMBER-X (Table~\ref{tab:overview}) is the fraction of the 80 perturbed grid trajectories that return to this reference equilibrium. From the same grid, we obtain the minimal critical shock as the smallest salinity-plane distance from the reference equilibrium to a perturbed initial condition that does not return to its basin. Figure~\ref{fig:models}i--l shows four example trajectories starting from perturbed salinity initial conditions at $285$ and $430\,\text{ppm}$, as for the 3-box and Boussinesq models. The reference state is the modern state at $285\,\text{ppm}$ and the strong state at $430\,\text{ppm}$.

To estimate local linear stability, we run a second, smaller ensemble of $9$ experiments per \CO{} level. Eight runs apply salinity perturbations of magnitude $0.01\,\gkg{}$, again arranged on a circle in the two-dimensional (NA, Tropical) box salinity space, plus one unperturbed reference run. Each run is integrated for $150$ model years. As for the Boussinesq model, we subtract the unperturbed reference run from the perturbed runs before fitting a discrete linear map to the annual increments for years 10--150. Local resilience is then again defined as $-\max_k\mathrm{Re}(\lambda_k)$, the slowest effective restoring rate of the linear map.

\subsection{PlaSim-LSG}
\label{sec:methods:plasim}

The last component of the hierarchy is the EMIC PlaSim-LSG, comprising a spectral moist primitive-equation atmosphere (T21, $\approx 5.6°\times 5.6°$, 10 vertical levels, \citet{Fraedrich2005PlanetSimulatorUser}) and the Large Scale Geostrophic (LSG) ocean \citep{Maier-Reimer1993MeanCirculationHamburg}, a full 3-D ocean circulation model at $3.5°\times 3.5°$ resolution with 22 vertical levels, coupled to a thermodynamic sea-ice scheme \citep{Semtner1976ModelThermodynamicGrowth} and a dynamic hydrological cycle.  With approximately $10^5$ degrees of freedom and a throughput of roughly 700 model years per CPU day, PlaSim-LSG is considerably more complex than CLIMBER-X. In particular, the PlaSim atmosphere component produces high-frequency chaotic variability and, through ocean-atmosphere coupling, yields chaotic ocean dynamics.

At $285\,\text{ppm}$ (pre-industrial) and $360\,\text{ppm}$ (contemporary) \CO{}, PlaSim-LSG exhibits a bistable AMOC with an on-state of $\approx 15\Sv{}$, measured as the streamfunction maximum in the latitude band $46°$--$66°\text{N}$, and an off-state (subpolar North Atlantic deep convection ceases) of $\approx 1-2\Sv{}$, both confirmed by long unforced simulations. \citet{Borner2026GlobalStabilityAtlantic} applied an edge-tracking algorithm \citep{Skufca2006EdgeOfChaos, Lucarini2017EdgeTracking} to locate an edge state (Melancholia state) of the AMOC in PlaSim-LSG at $285\,\text{ppm}$ and $360\,\text{ppm}$. This is an unstable invariant set on the complex basin boundary between the on and off states, where the system can linger for extended periods. The algorithm iteratively bisects pairs of initial conditions that converge to opposite attractors and tracks the resulting pseudotrajectory along the basin boundary until it reaches the edge state. The edge state found in PlaSim-LSG is a chaotic saddle characterised by persistent centennial AMOC oscillations ($\approx 120$\,yr period, amplitude $3$–$10\Sv{}$), driven by atmosphere–ice–ocean interactions in the North Atlantic. A complete description of the model configuration, its AMOC bistability, and the edge-tracking procedure is given in \citet{Borner2026GlobalStabilityAtlantic}, to which we refer the reader for full methodological details.

From the final iterations of edge tracking at each \CO{} level, we extract pairs of edge tracks: one converging to the on-state and one converging to the off-state, both initialised from near-boundary conditions that closely shadow the edge state before diverging. These trajectories provide a natural set of initial conditions from which transient behaviour relevant to resilience can be quantified. This is because they start near the basin boundary and therefore represent challenging recovery paths for the on-state. In total, we analyse 37 paired edge-track files at $285\,\text{ppm}$ and 38 at $360\,\text{ppm}$, i.e.\ 74 and 76 trajectories. From these, 8 (four towards each attractor) and 52 (19 towards the on-state and 33 towards the off-state) are retained as those trajectories that show a full convergence from the edge state to one of the stable equilibria. Dedicated long equilibrium simulations of the AMOC-on, AMOC-off, and edge states at each \CO{} level provide the attractor clouds against which these transients are evaluated.

We again reduce the high-dimensional PlaSim-LSG salinity output to the salinity of two geographical boxes. The North Atlantic readout is the mean salinity from $35°$--$80°\text{N}$ in the upper $1000\,\text{m}$, and the Tropical Atlantic readout covers $35°\text{S}$--$35°\text{N}$ in the upper $500\,\text{m}$. The on-, off-, and edge-state equilibrium trajectories determine the means associated with these states in this two-dimensional salinity plane. The covariance matrices of the scattered trajectory points are computed to obtain an approximate Gaussian distribution of data for each state. The convergence time is measured from the last visit to the edge-state $4\sigma$ Gaussian ellipse to the first entry into the target-attractor ellipse, and the critical-shock proxy is the gap between the edge-state and on-state ellipses, measured along the line joining their centres. Local resilience is quantified as the inverse width of the on-state fluctuation cloud, $[2\sqrt{\mu_{\max}(C)}]^{-1}$, where $\mu_{\max}(C)$ is the largest eigenvalue of the on-state equilibrium covariance matrix $C$. A broader cloud, i.e.\ larger salinity fluctuations around the on-state, corresponds to lower local resilience because the system appears less capable of absorbing internal variability. Under the assumption that the equilibrium fluctuations stem from a linear stochastic process with uncoupled dimensions and unchanged noise amplitude, $\mu_{\max}$ is inversely proportional to the slowest restoring rate $-\mathrm{Re}(\lambda_{\max})$ of the dynamics. This means that, under these assumptions, the proxy is consistent with local resilience as defined in the other models. Figure~\ref{fig:models}m--p shows the converged edge-track trajectories and the $4\sigma$ state regions at both \CO{} levels.

\section{Results}
\label{sec:results}

\begin{figure}[tp]
  \centering  \includegraphics[width=\textwidth,height=0.82\textheight,keepaspectratio]{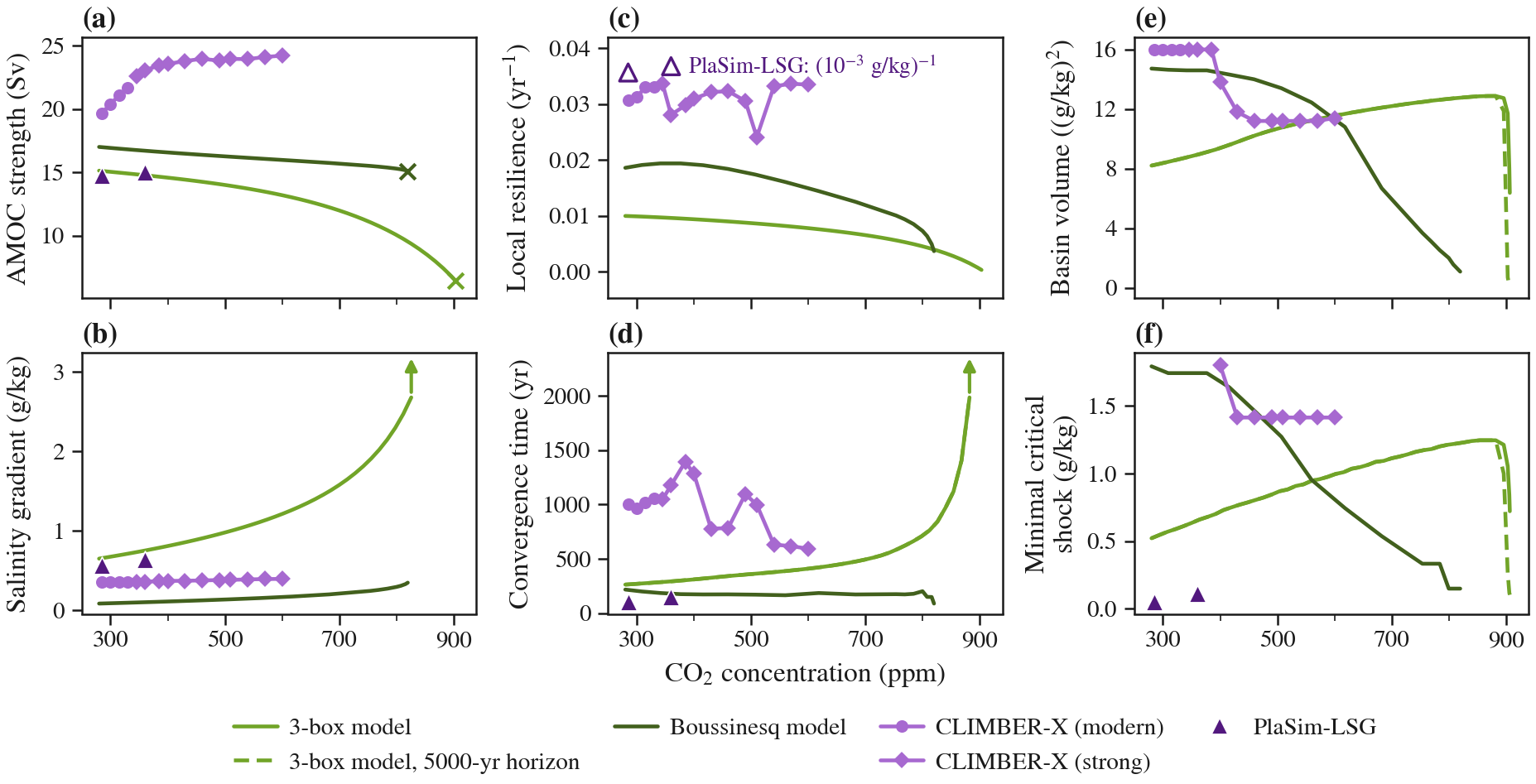}
  \caption{\textbf{Cross-model synthesis of AMOC resilience measures.}
   (a) shows equilibrium AMOC strength and (b) Tropical minus North Atlantic salinity gradient. Crosses in (a) mark the last found on-state equilibria. CLIMBER-X results are shown separately for the modern (circles) and strong (diamonds) reference states. Resilience measures are plotted against the \CO{} coordinate for each model, where available (c--f). Local recovery rates in (c) are measured in $\mathrm{yr}^{-1}$, except for PlaSim-LSG (hollow triangles), where it is measured as the inverse width of equilibrium fluctuations in $(10^{-3}\,\mathrm{g/kg})^{-1}$. Dashed 3-box curves in (e, f) use the $5000$-year horizon of the Boussinesq and CLIMBER-X experiments instead of $100\,000$ years. The model-specific definitions and implementation of each resilience quantifier are given in Section~\ref{sec:methods} and are summarised in Table \ref{tab:overview}. These results provide the basis for assessing which resilience signals are coherent across the model hierarchy (see also Table~\ref{tab:trends}).}
  \label{fig:synthesis}
\end{figure}

The trajectories from the described perturbation experiments are synthesised to give resilience estimates according to the respective definition of the measures (summarized in Table~\ref{tab:overview}). The evolution of the resilience measures along increasing \CO{} forcing is shown in Figure~\ref{fig:synthesis}, which forms the basis for the subsequent comparison and differentiation of the results. The models differ substantially in the dynamical characteristics of the AMOC, including its stationarity, multistability, and bifurcations. This structural heterogeneity in itself complicates the interpretation of our results on AMOC resilience within a common framework. We therefore first compare the equilibrium AMOC and the competing states that the perturbations can reach, and then discuss each resilience measure in turn.

The models do not agree on a consistent impact of atmospheric \CO{} on the equilibrium AMOC strength. The 3-box model exhibits AMOC weakening with increasing \CO{}, which is consistent with behaviour exhibited by the FAMOUS Earth System Model \citep{Bouttes2015NonlinearityOceanHeat}, the calibration target for the 3-box model \citep{Alkhayuon2019AMOCRateTipping}. The loss of the AMOC on-state in a bifurcation at a threshold \CO{} concentration, a Hopf bifurcation at about $908\,\text{ppm}$ in the \CO{}-extrapolated 3-box model, has, on the other hand, not been observed in FAMOUS. The Boussinesq on-state also weakens along the imposed forcing path, and it vanishes at high forcing values mimicking high \CO{}. This is consistent with a bifurcation threshold, though a definitive diagnosis of a bifurcation would require analytical treatment of the continuous model \citep{Dijkstra1997AMOCPDE, Noack2003FluidFlowHopfMeanField}. In CLIMBER-X and PlaSim-LSG, the equilibrium AMOC strength instead increases as the \CO{} concentration rises. It has been conjectured that this is due to a changing net surface freshwater flux, particularly in the Tropical Atlantic \citep{Willeit2024GeneralizedStabilityLandscape}, and is consistent with results under slow \CO{} forcing in a comprehensive Earth system model \citep{VanWesten2026FailureTrackStable}. Additionally, at large \CO{} concentrations in the CLIMBER-X model, a qualitatively different, stronger equilibrium AMOC state replaces the previous state when diminished Northern sea ice allows for additional deep-water convection in the Kara Sea and Nansen Basin \citep{Willeit2024GeneralizedStabilityLandscape}. This state serves as the reference state of our experiments from $345\,\text{ppm}$ onward. In PlaSim-LSG, the AMOC on-state vanishes at a \CO{} forcing of about $460\,\text{ppm}$ \citep{Borner2026GlobalStabilityAtlantic}, while CLIMBER-X does not lose its AMOC on-state at any \CO{} value investigated in the literature.

The characteristics of the AMOC off-state are also not consistent across the model hierarchy. The 3-box and Boussinesq models feature stable states with reversed AMOC flow. That is, the salinity gradient between the North and Tropical Atlantic reverses in both models, and the overturning changes direction. In the Boussinesq model, another stable equilibrium with two convective cells (polar upwelling and equatorial sinking) also attracts an increasing share of perturbations as forcing rises. These properties are likely affected by the simplified basin geography and missing processes such as mechanical surface forcing or Earth's rotation. The relevant alternative state in our CLIMBER-X experiments is a collapsed AMOC state with less than $1\Sv{}$ of overturning at $26°\text{N}$. In this state, deep-water formation in the North Atlantic has ceased, and without the northward salt transport of the overturning, salt accumulates in the upper tropical Atlantic while the upper North Atlantic and the Arctic freshen (SI Fig.~S2). The PlaSim-LSG model exhibits an AMOC off-state characterised by a shutdown of deep convection in the subpolar North Atlantic but a remnant weak overturning cell.

Qualitatively, AMOC multistability is a robust feature across the model hierarchy \citep{Dijkstra2026MultiStabilityPresentDayAMOC}. As we regard alternative stable states primarily as differentiations from the contemporary AMOC state, their exact characteristics are of less concern. It is nonetheless important to consider these differences, especially when interpreting the results for basin volume and minimal critical shock, which measure the distance to competing states that the perturbations can reach. In all four models, the states competing with the on-state in our experiments are associated with a weakened, collapsed, or reversed AMOC. Therefore, both measures can be read as resilience against an unfavourable AMOC state transition while not resolving any differences between the alternative states.

In all models, trajectories appear to spiral clockwise into the on state (Fig.~\ref{fig:models}). This rotation reflects the delayed coupling of the two boxes through the overturning. The overturning carries salinity anomalies of the Tropical Atlantic northwards, so that a saltier (fresher) tropical box subsequently raises (lowers) North Atlantic salinity. A saltier North Atlantic, in turn, strengthens the overturning, which then imports more of the relatively fresh water of southern origin into the tropical box and lowers its salinity. This is reflected in the local dynamics of the 3-box, Boussinesq, and CLIMBER-X models, as we obtain complex eigenvalues of the (estimated) Jacobian, consistent with oscillatory local dynamics.

Critical slowing-down theory predicts a decrease in the real part of the dominant Jacobian eigenvalue as the system approaches a bifurcation tipping point. This is indeed what we see in the local resilience of the 3-box and Boussinesq models, the two models whose on-state ceases to exist within the investigated forcing range. In the 3-box model, the restoring rate approaches zero approximately linearly in the final forcing steps, as expected when a complex-conjugate eigenvalue pair crosses the imaginary axis in a canonical Hopf bifurcation. The steeper final decline in the Boussinesq model is instead reminiscent of the square-root scaling near a saddle-node bifurcation, although the type of bifurcation has not been determined there. Local resilience of the CLIMBER-X AMOC, whose on-state persists over the whole forcing range, shows no clear trend with increasing \CO{}. In the PlaSim-LSG model, the trajectory cloud forming the quasistationary on-state equilibrium slightly decreases in size between 285 and $360\,\text{ppm}$. Under the assumptions stated in Section~\ref{sec:methods:plasim}, this would correspond to stronger local resilience.

The convergence time aggregates generally increase with \CO{} forcing in the 3-box and PlaSim-LSG models, and in CLIMBER-X up to $385\,\text{ppm}$. In PlaSim-LSG, the mean transit time from the edge state to the on-state increases from 105 to 151 years, although the $285\,\text{ppm}$ value rests on only four converging tracks and is a less robust estimate. A longer recovery can be interpreted as a loss of resilience, as the AMOC is outside its usual operating regime for longer. The mechanisms behind these increases differ, however. In the 3-box model, the convergence time grows together with the characteristic return time of small perturbations. The recovery from large perturbations thus inherits the critical slowing down of the on-state. In CLIMBER-X, strongly freshened initial conditions temporarily weaken the AMOC to 1--$2\Sv{}$ for several centuries before it recovers abruptly (Fig.~\ref{fig:models}i). The increase of the mean up to $385\,\text{ppm}$ is carried by those 24 of the 80 perturbations that no longer return at one or more \CO{} levels from $400\,\text{ppm}$ onward. Their mean return time grows from about 1600 years at $285\,\text{ppm}$ to 3000 years at $385\,\text{ppm}$, whereas that of the remaining 56 perturbations stays between about 640 and 750 years (see SI). The perturbations that later collapse the AMOC therefore recover ever more slowly as \CO{} increases, while local resilience shows no corresponding signal. Above $385\,\text{ppm}$, the mean convergence time in CLIMBER-X decreases non-monotonically because these slowest perturbations leave the set of returning trajectories. A shrinking basin can thus shorten the mean convergence time because it is conditional on return, and the finite integration time is therefore an additional sensitive parameter. At $400\,\text{ppm}$, several CLIMBER-X trajectories still show large salinity excursions at the end of the analysis window, and the number of returned perturbations increases from 63 after 4500 years to 69 after 5000 years (see SI Fig.~S2). It is possible that some of the perturbations counted as non-returning would eventually return to the on-state, thereby increasing the estimated basin volume and the mean convergence time. This highlights a general limitation of numerically computed non-local resilience in the presence of long transients \citep{Borner2026GlobalStabilityAtlantic}, which we quantify with the 3-box model at the end of this section.

In the Boussinesq model, the mean convergence time falls across the forcing range, with intermediate increases. These means are similarly computed on a shrinking set of returning perturbations as the basin contracts, but the 27 perturbations that return at every forcing value also show an overall decrease. On the other hand, the characteristic return time of small perturbations increases as local resilience decreases. In this model, the recovery of large perturbations in the salinity plane is therefore not governed by the slowest linear mode, contrary to the 3-box model.

The basin volume of the on-state initially rises in the 3-box model when \CO{} increases. This is surprising insofar as it indicates that, in this interpretation, the AMOC's resilience strengthens, while local resilience declines. Only in the immediate proximity to the bifurcation threshold of the 3-box model do we see a sharp decrease in volume as the basin contraction implied by the bifurcation finally enters the $\pm2\gkg{}$ salinity region under investigation. The sampled Boussinesq on-state basin contracts monotonically across the forcing range as an increasing share of perturbations reaches the two-cell circulation state. In CLIMBER-X, all probed perturbations return to the reference state up to $385\,\text{ppm}$. This is consistent with the results of \cite{Willeit2024GeneralizedStabilityLandscape}, who employ hysteresis experiments to find that the off-state is not stable for these \CO{} forcings. From $400\,\text{ppm}$ onward, the sampled on-state basin contracts, as initial conditions with a strongly freshened North or Tropical Atlantic box no longer return and, from $430\,\text{ppm}$, collapse the AMOC. The results of the 3-box model and of CLIMBER-X show that interpreting basin volume as a resilience measure may be practically complicated by the finite perturbation region. Changes of the basin outside this region remain invisible, as in CLIMBER-X below $400\,\text{ppm}$, and the contraction of the 3-box basin reaches into the region only for the highest probed \CO{} values. The forcing range for which an expected reduction in basin volume is observable under this regime may be limited.

Finally, the minimal critical shock changes in the same direction as basin volume in every model where both are available. This can be seen as the generic case because of their common dependence on the position of the basin boundary. It increases in the 3-box model and PlaSim-LSG and falls in the Boussinesq model. In CLIMBER-X, it is only defined from $400\,\text{ppm}$ onward, where it decreases and subsequently stabilises. The increase in the 3-box and PlaSim-LSG models would mean greater resilience, as larger perturbations are needed to push the AMOC to diverge from the on-state. Again, we see a decrease in the 3-box model's minimal critical shock only in the immediate vicinity of the bifurcation, where the basin contraction becomes visible.

The computational efficiency of the 3-box model also allows us to quantify how the finite integration horizon affects the non-local measures in this model (dashed lines in Fig.~\ref{fig:synthesis}e, f). Up to $882\,\text{ppm}$, every initial condition that converges to the on-state does so within 5000 years, and the estimates for both horizons coincide. Above that forcing, the 5000-year basin volume and minimal critical shock drop below the true asymptotic values. The 5000-year mean convergence time, which cannot exceed the horizon, stops increasing at a value of 3800 years, whereas the $100\,000$-year estimate continues to rise to 8900 years. With the shorter horizon, the 3-box model therefore shows an abrupt loss of non-local resilience at a forcing level where its asymptotic basin still covers three quarters of the sampled region. As discussed, a similar discrepancy between the true asymptotic properties and the finite-time numerical experiment results is likely for the CLIMBER-X model, and at least possible for the Boussinesq model.

\section{Discussion}
\label{sec:discussion}

Our multi-model, multi-measure comparison of AMOC resilience highlights the complexity of rigorously characterising the real-world AMOC. The picture emerging from the comparison is confounded by the challenge of defining conceptually consistent resilience metrics across models. We tackled this by projecting the high-dimensional dynamics onto two geographical salinity means corresponding to the state variables of the 3-box model. While selecting a reduced state space is necessary for cross-model comparison, it inevitably involves information loss. The quantification of resilience may thus be sensitive to the choice of projection. Moreover, by sampling perturbations only in this two-dimensional space, we have tested the resilience of the AMOC against a rather specific, idealised set of perturbations. Perturbations due to anthropogenic forcing may also act in orthogonal directions, e.g. by affecting the ocean temperature field.

The analysis is further complicated by differences in the models' dynamical characteristics, such as the nature and number of their equilibrium states. Table~\ref{tab:trends} summarises the trends of resilience along an increasing global-warming forcing coordinate, which corresponds to the atmospheric \CO{} concentration in the CLIMBER-X and PlaSim-LSG models while mimicking the effect of \CO{} in the Boussinesq and 3-box models. No measure changes in the same direction in all four models. Within models, we see inconsistencies in resilience trends of different measures, and in no model do all measures agree over the whole forcing range. The notion of a real-world AMOC at risk of bifurcation tipping due to anthropogenic influences would suggest a decrease in all resilience measures discussed near the bifurcation point. That is because local resilience, as well as basin volume, must vanish at a bifurcation point. The mean convergence time over the shrinking basin and the minimal critical shock follow mechanistically. The simple bifurcating 3-box model eventually produces a decrease in all resilience measures, but only as it enters the direct proximity of the bifurcation, and the on-state basin contracts to a smaller size than the $\pm2$\gkg{} salinity region. Nevertheless, the agreements and disagreements follow some discernible patterns.

\begin{table}[t]
  \centering
  \small
  \setlength{\tabcolsep}{4pt}
  \caption{\textbf{Qualitative trends with increasing \CO{} forcing.} Arrows give the direction of change of each quantity and, in brackets, whether this corresponds to increasing ($+$) or decreasing ($-$) resilience. The decrease of the CLIMBER-X convergence time above $385\,\text{ppm}$ reflects the exclusion of perturbations that no longer return. Values are shown in Fig.~\ref{fig:synthesis}.}
  \label{tab:trends}
  \begin{tabular}{*{5}{>{\raggedright\arraybackslash}p{2.9cm}}}
    \toprule
    & \textbf{3-Box model} & \textbf{Boussinesq} & \textbf{CLIMBER-X} & \textbf{PlaSim-LSG} \\
    \midrule
    AMOC strength & $\downarrow$ & $\downarrow$ & $\uparrow$ & $\uparrow$ \\
    End of on-branch & Hopf bifurcation at ${\approx}908\,\text{ppm}$ & No on-state beyond ${\approx}820\,\text{ppm}$ & Not known in literature & ${\approx}460\,\text{ppm}$ \\
    Competing state & Reversed & Reversed, two-cell & Collapsed & Collapsed \\
    \midrule
    Local resilience & $\downarrow$ ($-$) & $\downarrow$ after slight $\uparrow$ ($-$) & No trend & Slight $\uparrow$ ($+$) \\
    Convergence time & $\uparrow$ ($-$) & $\downarrow$ ($+$) & $\uparrow$ ($-$) up to $385\,\text{ppm}$, then $\downarrow$ & $\uparrow$ ($-$) \\
    Basin volume & $\uparrow$ ($+$), sharp $\downarrow$ ($-$) near bifurcation & $\downarrow$ ($-$) & Constant up to $385\,\text{ppm}$, then $\downarrow$ ($-$) & -- \\
    Minimal critical shock & $\uparrow$ ($+$), sharp $\downarrow$ ($-$) near bifurcation & $\downarrow$ ($-$) & Undefined up to $385\,\text{ppm}$, then $\downarrow$ ($-$) & $\uparrow$ ($+$) \\
    \bottomrule
  \end{tabular}
\end{table}

Local resilience behaves as predicted by critical slowing-down theory wherever the on-state approaches the end of its existence within the forcing range. The decrease in the 3-box and Boussinesq models is consistent with critical slowing down occurring prior to a bifurcation-mediated AMOC collapse. We note that evidence for a destabilisation of an active AMOC equilibrium as a result of an increase in \CO{} remains scarce and ambiguous in comprehensive climate models \citep{Bonan2022TransientEquilibriumResponses, Gerard2024DiagnosingCausesAMOC, Cini2025NoiseshapedHysteresisCycles, Borner2026GlobalStabilityAtlantic, VanWesten2026FailureTrackStable}. In particular, the CLIMBER-X model does not show such a collapse and, fittingly, shows no clear trend in local resilience. In PlaSim-LSG, the on-state is reported to vanish at about $460\,\text{ppm}$ \citep{Borner2026GlobalStabilityAtlantic}. However, our analysis suggests a strengthening of local resilience, as evidenced by a reduction in the stationary variance of the quasi-equilibrium state. With only two forcing levels, we cannot determine whether critical slowing down would emerge closer to that threshold. It is important to stress that these quantities, like all other resilience measures, are obtained at equilibrium, and the real-world AMOC is likely still adapting to rapid anthropogenic influences. Therefore, the direct implications for the real-world applicability of CSD-based early warning signals remain limited.

The contraction of the on-state basin in the CLIMBER-X model at high \CO{} concentrations offers new insight into the dynamics of this Earth system model. In our experiments, instantaneous salinity perturbations alone lead to a collapsed AMOC state that persists through the 5000-year analysis horizon. This state strongly resembles the collapsed state in the stability landscape of \citet{Willeit2024GeneralizedStabilityLandscape}, which had only been reachable via a slow hysteresis experiment using persistent North Atlantic freshwater forcing. Prolonged freshwater pulses or hosing have previously been found to leave the AMOC in a long-lived weakened or collapsed state in several models \citep{Renssen2002ModelingEffectFreshwater, Rahmstorf2005AMOCHystersis, Stouffer2006InvestigatingCausesAMOC, Willeit2024GeneralizedStabilityLandscape, Jackson2023UnderstandingAMOCStability, VanWesten2024PhysicsBasedEWS}, whereas instantaneous salinity perturbations of the initial state were followed by full recovery \citep{Vellinga2002GlobalClimaticImpacts, Bitz2007RatesThermohalineRecovery}. To our knowledge, a persistent collapse resulting solely from initial salinity perturbations, without any freshwater flux, has not been reported for CLIMBER-X or other models of similar complexity. The possibility that pulse perturbations could lead to an AMOC collapse is therefore a novel observation and should inspire future research. The corresponding loss of resilience in terms of basin volume, i.e., a growing risk of shock-induced tipping, is concerning and would not be detected by CSD-based indicators.

The minimal critical shock provides context for the results on basin volume, since the two change in the same direction across all models where both are available. In the 3-box model, the increase in basin volume is at least in part mediated by an expansion of the basin boundary at the point closest to the on-state, which governs the minimal critical shock. This point generally does not coincide with the edge state, which marks the most likely point to cross the basin boundary under weak stochastic forcing \citep{Freidlin1998RandomPerturbationsDynamical}. Whether a noise-induced transition is expected to follow the so-called instanton path via the edge state, i.e. the most probable transition path in the weak-noise limit \citep{Grafke2019NumericalComputationRare, Soons2025MostLikelyNoiseinduced}, or a possibly more direct path through the closest point on the basin boundary in the direction of the minimal critical shock, depends on the noise structure. For example, transitions under heavy-tailed Lévy noise are better represented by singular shocks across the basin boundary \citep{Lucarini2022LevyNoiseGaussiannoiseinduced, DelAmo2025EscapeJumpsDiffusion}.
The result of the PlaSim-LSG model is consistent with the interpretation of a distancing saddle on the basin boundary of the 3-box model. This is because, in this case, we are measuring the distance between the on-state and the edge state, which was directly approximated using an edge-tracking algorithm \citep{Borner2026GlobalStabilityAtlantic}. In the Boussinesq model and in CLIMBER-X, by contrast, the minimal critical shock decreases because competing states take over or newly appear within the probed region. The inconsistent trends in minimal critical shock observed across all four models should be examined in a broader selection of models going forward, as it may reveal important information about the most likely transition path in an AMOC collapse.

The non-local measures depend on the horizon over which convergence is assessed. In the 3-box model, the 5000-year estimates of basin volume and minimal critical shock collapse near the bifurcation while their asymptotic counterparts remain large. A finite horizon can therefore change the values and trends of these measures, and it does so where recovery is slowest, i.e., close to a tipping point or near an edge state, where resilience estimates matter most. For any horizon, the finite-horizon basin volume and minimal critical shock are lower bounds on their asymptotic values. The mean convergence time of returning trajectories is biased towards fast returns, as slow returns are excluded. Where convergence cannot be verified within the affordable integration time, as is generally the case for comprehensive climate models, resilience can thus be misspecified if such estimates are read as properties of the asymptotic basin of attraction. This applies directly to our CLIMBER-X results. There, slow recovery is governed by multi-centennial weak-AMOC transients. The non-returning runs remain in a collapsed state over their final 500 years, but whether they would eventually return cannot be determined from our experiments.

At the same time, finite-time measures are well-defined resilience measures in their own right \citep{Schultz2018ShockFirstExitTime, Morr2026ComputingResilienceMeasures}. Finite-time basin volume quantifies the share of perturbations from which the system recovers within a prescribed time. In applications, this can be of interest when recovery occurs within a time span that is relevant to society or other components of the climate system. A perturbation from which the AMOC recovers only after several millennia would, on such time scales, have effects equivalent to a permanent collapse. The horizon should therefore be chosen to match the question at hand and reported as part of the measure.

The discrepancies and consistent behaviours observed across measures and models indicate a clear need for a more careful selection of resilience measures, state space projections, and models. In principle, the evolution of resilience measures could provide valuable insight into the mechanistic changes the AMOC undergoes under climate change. It is not a priori expected that simple models exhibit the same resilience behaviour as complex models, and none may represent the true AMOC dynamics well enough to generalise our findings. Instead, we offer a first insight into whether and how resilience can be consistently defined and computed across models of varying complexity. Our results also caution against relying solely on one resilience measure, such as the popular notion of local resilience. For example, CSD-based indicators would miss the form of non-local resilience loss seen in CLIMBER-X, and basin-based measures would detect the approaching bifurcation of the 3-box model only once it is imminent. 

Experiments with higher-fidelity models may help settle some of the discrepancies that arose here, but computational costs are likely to prohibit large ensembles of perturbed initial conditions. On the other hand, if the real-world AMOC is indeed approaching a bifurcation threshold, we expect insights from the simple 3-box model to be valuable, especially as many current climate models struggle to reproduce this threshold \citep{Valdes2011BuiltStability, Liu2017OverlookedPossibilityCollapsed, McCarthy2023TrustAMOCProjections}. Basing the analysis of resilience on the equilibrium properties of the AMOC introduces additional caveats, as an AMOC transition during rapid global warming could also occur without crossing a bifurcation threshold \citep{VanWesten2026FailureTrackStable}. We stress that results from any model in this regard should be interpreted with caution and treated as abstractions of real-world AMOC characteristics.

We hope to inspire future research on the AMOC and other natural systems under the framework of dynamical system resilience. Its system-agnostic nature enables effective comparison of system dynamics, even as questions remain about its consistent adaptability across model hierarchies.

%% Statements required by Copernicus journals (ESD).
\codedataavailability{The Supplementary Information referred to throughout the text will be made available with the journal version of this article. At that time, the simulation code and experiment outputs will also be shared in a separate repository. The PlaSim-LSG simulation data by \citet{Borner2026GlobalStabilityAtlantic} are stored on Zenodo under the DOIs 10.5281/zenodo.17053348 and 10.5281/zenodo.20270588.}

%\authorcontribution{\todo{author contributions}}

%\competinginterests{\todo{competing interests statement}}

\begin{acknowledgements}
This is ClimTip contribution \#205; the ClimTip project has received funding from the European Union's Horizon Europe research and innovation programme under grant agreement No. 101137601.
\end{acknowledgements}

\bibliographystyle{copernicus}
\bibliography{references}

\end{document}